\documentclass[aps,prl,twocolumn,superscriptaddress,footinbib,floatfix,raggedbottom]{revtex4-2}
\usepackage{amsmath,amssymb,bm}
\usepackage{graphicx}
\usepackage{microtype}
\usepackage{xcolor}
\usepackage{comment}
\usepackage[hidelinks]{hyperref}
\newcommand{\jp}{\mathbf j_p}
\newcommand{\nuu}{\bm\nu}
\newcommand{\W}{W}
\newcommand{\ttau}{\widetilde\tau}
\begin{document}

\title{Wilson Loops of the Paramagnetic Velocity in Density Functional Theory}
\author{Stefano Pittalis}
\affiliation{Istituto Nanoscienze -- CNR, S3, Via G. Campi 213/A, 41125 Modena, Italy}
\author{Jacques K. Desmarais}
\affiliation{Dipartimento di Chimica, Università di Torino, via Giuria 5, 10125 Torino, Italy}
\date{\today}

\begin{abstract}
We show that real-space topology enters the exchange--correlation (xc) energy in current-density functional theory. We prove that the density and the complete family of Wilson loops determine the paramagnetic current up to gauge, establishing an exact gauge-invariant representation of the xc functional{} on both simply and multiply connected domains. On the punctured plane we compare two states with matched particle densities and identical zero vorticity but opposite loop phases. Fock exchange is lower at half flux than at zero flux.{} In a two-electron ring, correlation more than offsets the decrease in exchange, making the xc energy higher at half flux than at zero flux. For the Aharonov--Bohm gas we fit the exchange excess using the asymptotic Wilson loop. A gauge-invariant meta-generalized-gradient approximation retains an imprint of the loop phase in its kinetic-energy density and improves on local approximations. In simply connected systems such as Hooke's atom, vorticity fixes every loop phase. Yet the difficulty of computing vorticity reliably led Zhu and Trickey [J.~Chem.\ Phys.\ \textbf{125}, 094317 (2006)] to call for a gauge-invariant alternative. Motivated by the vorticity-squared correction of the local-vorticity approximation, we construct, as a proof of concept, an expression involving Wilson loops in place of vorticity. We thereby achieve self-consistency without evaluating vorticity or imposing a low-density cutoff.
\end{abstract}
\maketitle

{\em Introduction}.
In the Aharonov--Bohm (AB) effect, electrons respond to a magnetic
flux confined to a region they cannot enter~\cite{aharonov1959significance,berry1984quantal,OlariuPopescu1985,XiaoChangNiu2010,yu2025quantum}. The system remains sensitive to the flux, even though the magnetic field vanishes everywhere over the electronic domain. How does
information about this flux enter the exchange-correlation (xc)
energy? 

In current-density functional theory (CDFT), the xc energy
depends on the density $n$ and the paramagnetic current $\jp$.
Since $\jp$ is gauge dependent, Vignale and Rasolt~\cite{VR87,VR88}
proposed using vorticity $\boldsymbol{\nu}=\boldsymbol{\nabla} \times \mathbf{u}_p$: the gauge-invariant curl of the paramagnetic velocity
\begin{equation}
 \mathbf u_p = \jp/n.
 \label{eq:up}
\end{equation}
They also introduced the local-vorticity approximation (LVA) which extends the local-density
approximation (LDA) by using a uniform magnetic electron gas with prescribed density and vorticity~\cite{VR87,VR88,SkudlarskiVignale1993,SkudlarskiVignale1994Erratum}.\endgraf
For AB physics, we may instead consider another model system: a 2D electron gas with a hole that is threaded by a magnetic flux. Inside the plane,  the integral of the vorticity gives, by Stoke's theorem, the circulation $\Gamma[\mathcal{C}]=\oint_\mathcal{C} d \boldsymbol{\ell} \cdot \mathbf{u}_p$ around its boundary $\mathcal{C}$. Yet, vorticity cannot determine the circulation flowing around the hole. The phase factor associated to such circulation is the so-called Wilson loop $\W[\mathcal{C}]=\exp\!\left(i\Gamma[\mathcal{C}]\right)$~\cite{Wilson1974,YuEtAl2011,ahn2018band}. It is topological in origin and gauge-invariant, even though the circulation itself is gauge-dependent. Topology plays a central role in band theory~\cite{Resta1994,xiao2005berry,shi2007quantum,MarzariEtAl2012,
HasanKane2010,BansilLinDas2016,marrazzo2020emergent,picozzi2024spin} and in quantum motion on curved surfaces and closed paths~\cite{FerrariCuoghi2008,FerrariEtAl2008Cylinder,PylypovskyiEtAl2015,AraujoFilhoReisGhosh2022}.
Yet its role in xc approximations remains largely unexplored.

Here we derive a reconstruction theorem: $n$ and all $W$ determine $\jp$ up to gauge. This establishes an
exact gauge-invariant representation of the xc functional, encompassing local vorticity and global topological information.{} We show that states in a two-electron annulus with matched particle densities and identical zero vorticity but different Wilson loops can have different xc energies. We derive an exact topological condition of the xc functional in the limit of perfect confinement.

We also show that Wilson loops turn out to be useful even for (simply-connected) systems without holes. In computational CDFT, the LVA requires density cutoffs and discontinuities at fractional fillings ~\cite{ZhuTrickey2006,LeeColwellHandy1994,LeeHandyColwell1995,OrestesMarcassoCapelle2003,Tellgren2014,FerconiGellerVignale1995,Saarikoski2003}. Zhu and Trickey found the vorticity itself
hard to compute in Hooke's atom~\cite{ZhuTrickey2006}. They called for an alternative
gauge-invariant formulation of CDFT.\endgraf
In present formulations of current and spin-current DFT~\cite{Dobson1993,Becke02,TaoPerdew2005,PittalisOEP2006,PittalisCS2007,
BatesFurche2012,FurnessEtAl2015,BaerKronik2018,RichterEtAl2023,
PittalisVignaleEich2017,comaskey2022role,DesmaraisPRM2024,DesmaraisPRL132,
DesmaraisPRL133,DesmaraisPRL134,DesmaraisPRL136,HuebschTranMarsman2025,
LiebSchrader2013,TellgrenKvaalHelgaker2014,LaestadiusTellgren2018,
LaestadiusEtAl2019},
$\mathrm{U}(1)\times\mathrm{SU}(2)$ gauge-invariant
meta-GGAs \cite{PittalisVignaleEich2017,DesmaraisPRL132}
bypass the LVA and vorticity-based generalized gradient approximations
(GGAs). They use $\mathbf u_p$ without taking its curl.
We show here that in the AB gas their gauge-invariant
kinetic-energy density $\ttau_\sigma$ retains an imprint of the
Wilson loop.\endgraf
Here, we also answer Zhu and Trickey's call more directly. In Hooke's atom, our fitted
Wilson-loop correction to LDA exchange converges without evaluating vorticity.

{\em CDFT: a reminder}.~
Nonrelativistic density functional theory (DFT) uses the particle density $n$
as its basic variable for electrons in a scalar potential $V$.
CDFT includes coupling to a vector potential ${\mathbf A}$ and takes
$n$ and the paramagnetic current $\jp$ as its basic variables.
We use Hartree atomic units, $\hbar=m_e=e=4\pi\epsilon_0=1$. The energy functional is~\cite{VR87,VR88}
\begin{align}
E_{V,\mathbf A}[n, \mathbf j_p] &=T_s[n, \mathbf j_p]+E_H[n]+E_{\rm xc}[n, \mathbf j_p] \notag\\
 &\quad +\int\mathbf j_p\!\cdot\!\mathbf A\,d\mathbf r  +\int n \widetilde{V}  d\mathbf r,
 \label{eq:dftenergy}
\end{align}
where $T_s$ and $E_H$ are the Kohn--Sham kinetic and Hartree energies,
$\widetilde V=V+A^2/2$, and $E_{\rm xc}$ contains the remaining many-body
effects. The occupied Kohn-Sham (KS) orbitals give
\begin{equation}
 n=\sum_{i\in {\rm occ}}|\varphi_i|^2,
 \qquad
 \jp=\operatorname{Im} \sum_{i\in {\rm occ}}\varphi_i^*\nabla\varphi_i,
 \label{eq:njp}
\end{equation}
where $\operatorname{Im}$ denotes the imaginary part. We resolve spin for KS quantities,
with $n=\sum_\sigma n_\sigma$, $\jp=\sum_\sigma\mathbf j_{p,\sigma}$, and
$E_x=\sum_\sigma E_{x\sigma}$.

Under $\Psi\to e^{i\chi}\Psi$ and
$\mathbf A\to\mathbf A-\nabla\chi$, the density is unchanged and
$\jp\to\jp+n\nabla\chi$. Hence the magnetic field, physical current
$\mathbf j=\jp+n\mathbf A$, and vorticity
$\boldsymbol{\nu}=\nabla\times \mathbf u_p$ are gauge invariant.

Gauge invariance led Vignale and Rasolt to write~\cite{VR87,VR88}
\begin{align}
E_{\rm xc}[n,\mathbf j_p]=\bar E_{\rm xc}[n,\bm\nu]\;.
\label{eq:VRT}
\end{align}
Eq.~\eqref{eq:VRT} expresses the current dependence of the xc energy through vorticity. On multiply connected domains, Wilson loops extend
this representation to retain global topological information.

{\em Accounting for nontrivial domain topology}.
In the Aharonov--Bohm (AB) setting, the external vector potential $\mathbf A$ is a connection. %
Its Wilson loop along a closed path $\mathcal C$ is
\begin{equation}
 W_A[\mathcal C]=\exp\!\left(i\oint_{\mathcal C}\mathbf A\cdot d\boldsymbol\ell\right).
 \label{eq:WA}
\end{equation}
With our $-i\nabla+\mathbf A$ convention, the magnetic phase factor for an
electron following the same oriented path is $W_A[\mathcal C]^{-1}$. If the path winds around the excluded magnetic flux, it cannot be shrunk to a point within the electronic domain. The phase can therefore remain observable even though the magnetic field vanishes everywhere the electrons move.

We now construct Wilson loops from the CDFT basic variables via the
paramagnetic velocity $\mathbf u_p$. 
This ratio is undefined at $n=0$, so we work on each connected
component of the region where $n>0$. Under a gauge transformation, $\mathbf u_p\to\mathbf u_p+\nabla\chi${} while $\mathbf A$ shifts by
$-\nabla\chi$. Thus $\mathbf u_p$ acts as a connection with
curvature $\nuu$.

Consider now the paramagnetic circulation around a closed curve $\mathcal{C}$ and its Wilson loop by
\begin{equation}
 \Gamma[\mathcal{C}]=\oint_\mathcal{C}\mathbf u_p\!\cdot d\bm\ell,
 \qquad
 \W[\mathcal{C}]=\exp\!\left(i\Gamma[\mathcal{C}]\right).
 \label{eq:W}
\end{equation}
Under an allowed gauge transformation, $\Gamma[\mathcal C]$ may change by
$2\pi k_{\mathcal C}$ with $k_{\mathcal C}$ being an integer, while $W[\mathcal C]$ is unchanged. We stress that even when the physical current vanishes, the paramagnetic velocity
can have a nonzero circulation. Since $\mathbf j=\jp+n\mathbf A$,
$\mathbf j=0$ implies $\jp/n=-\mathbf A$ and hence $W=W_A^{-1}$.\endgraf For a small contractible loop $\mathcal C_A$ of area $\mathcal A$,
\begin{equation}
 \nuu(\mathbf r)\!\cdot\hat{\mathbf n}
 =-i\lim_{\mathcal{A}\to0}\frac{\log \W[\mathcal{C}_\mathcal{A}]}{\mathcal{A}}.
 \label{eq:nufromW}
\end{equation}
Here $\hat{\mathbf n}$ is fixed by the orientation of the loop, and the logarithm is taken on the branch continuous near $\W=1$. Thus vorticity determines the Wilson loops of arbitrarily small paths. On a simply connected domain, every closed path bounds a surface within the electronic domain. If $\mathcal C=\partial\mathcal S$, Stokes' theorem gives
\begin{equation}
 \Gamma[\mathcal{C}]=\int_\mathcal{S}\nuu \cdot\hat{\mathbf n} \ d\mathcal{S},
 \qquad
 \W[\mathcal{C}]=\exp\!\left(i\int_\mathcal{S}\nuu \cdot\hat{\mathbf n} \ d\mathcal{S}\right).
 \label{eq:stokes}
\end{equation}
Vorticity fixes every $W$ on a simply connected domain. A loop around
a hole can carry an extra phase because it need not bound a surface
within the domain.\endgraf
Two admissible paramagnetic velocities have the same Wilson loops
on all closed paths if and only if they differ by an allowed
gauge transformation. Section~S1 of the Supplemental Material~(SM) gives the assumptions and proof, including large gauge transformations.

The CDFT analogue of Giles' Abelian reconstruction theorem~\cite{Giles} thus reads
\begin{equation}
\{W[\mathcal{C}]\}_{\mathcal{C}}\ \Longleftrightarrow\
 \left[ \mathbf u_p \right]_{\mathrm{gauge}}\;,
 \label{eq:reconstruction}
\end{equation}
where $\mathcal C$ runs over all closed paths in the electronic domain.
At fixed $n$, a loop family is realizable if a single admissible
current $\jp$ generates all its phases via Eq.~\eqref{eq:W}.
Eq.~\eqref{eq:reconstruction} then fixes $\jp$ up to gauge.
For a fixed domain and gauge-covariant admissible state space, gauge invariance therefore gives
\begin{equation}
E_{\rm xc}[n,\mathbf j_p]= \bar{E}_{\rm xc}\left[n,\left\{W[\mathcal C]\right\}_{\mathcal C}\right].
 \label{eq:xc-reconstruction}
\end{equation}

Eq.~\eqref{eq:xc-reconstruction} is exact on both simply and
multiply connected domains. Its Wilson loops already encode
vorticity [Eq.~\eqref{eq:nufromW}]. On a simply connected domain
the converse holds~\footnote{If $\mathbf u_p$ extends so the loops bound surfaces, its curl (possibly distributional) fixes their phases. The extension supplies any missing loop data.}.
Vorticity determines every $W$ [Eq.~\eqref{eq:stokes}], so
Eq.~\eqref{eq:xc-reconstruction} reduces exactly to Eq.~\eqref{eq:VRT}.
More generally, if $b$ loops form an integer basis for the
independent windings, their phases and the vorticity fix every
$W$ [SM, Eq.~(S3)].

A ring current need not imply a hole in the electronic domain.
Yet an AB model can help explain a ring's magnetic response.
For porphyrin nanorings proposed for molecular AB interferometry,
Cheng \emph{et al.}~\cite{Cheng2025} extracted effective masses by fitting
field-dependent orbital energies to a particle-on-a-ring model. Deng \emph{et al.}~\cite{Deng2022}
calculated the ring-current susceptibility of a related complex.
Iwakiri \emph{et al.}~\cite{Iwakiri2024} observed AB oscillations
in a gated graphene ring. The gates need not exclude all
electrons from its interior.
Viefers \emph{et al.}~\cite{Viefers2000} found nonzero density
at the center of a two-electron ring.
\emph{In principle}, vorticity fixes $W$ if $n>0$ and $\mathbf u_p$ is
regular on a surface spanning the ring. \emph{In practice},
dividing by small $n$ and then taking the curl of $\jp/n$
can amplify numerical errors.
Zhu and Trickey~\cite{ZhuTrickey2006} traced a spurious vorticity peak
in the tail of Hooke's atom to cancellation in the interacting
wave-function expansions used to compute $n$ and $\jp$. Eq.~\eqref{eq:W}
integrates $\jp/n$ along the ring, where $n$ can remain high.
This bypasses the curl and avoids sampling the dilute region.\endgraf
\emph{But, what if the loop itself lies in the dilute region?} For the
high-field triplet of Hooke's atom~\cite{ZhuTrickey2006}, we translate
the vorticity-squared LVA correction into $C\int n^2(1-\operatorname{Re}W)\,d^3r$,
added to LDA exchange. We fitted
$C$ to reproduce $E_{\rm xc}$.  Our axially
symmetric self-consistent calculation converged without evaluating vorticity
or imposing a low-density cutoff (SM, Sec.~S4 for details on the calculation).\endgraf
In device models confining carriers to an annulus or torus, our theorem
[Eq.~\eqref{eq:reconstruction}] reveals an exact condition absent from
the vorticity formulation [Eq.~\eqref{eq:VRT}].
In the limit of perfect confinement, at fixed $n$ and $\nuu$,
$E_{\rm xc}$ can depend on $\jp$ only through $W$~\footnote{At fixed $\nuu$, one $W$ fixes all loop phases. Together with $n$, these fix $\jp$ up to gauge.}.\endgraf
This holds for both exchange and correlation.{} In the two-electron annulus of Sec.~S5, the xc energy is higher at half flux than at zero flux. Exchange is the
leading xc contribution at weak coupling, yet it need not dominate
the response to $W$~\footnote{For two fully spin-polarized electrons on an annulus we used effective atomic units ($m^*=1$), a hard wall at $r=1.25$ and repulsion $w(d)=(d^2+0.25^2)^{-1/2}$. At zero flux $v(r)=0.18(r-3)^2$. At half flux we adjusted $v$ to match the particle density $n$ numerically ($\nuu=0$ in both states). Exact diagonalization and KS inversion give $|E_c|\simeq0.02|E_x|$ at either flux, yet $\Delta E_c\simeq-1.5\,\Delta E_x$ ($W=+1$ minus $-1$).}.
Does $E_x$ change with $W$ at fixed $n$ and $\nuu$?
We adapt the uniform-gas reference~\cite{GouldPittalis2024ELDA,LoosGill2013Ring,LoosBallGill2014GLDA,KohnMattsson1998Edge}
to a punctured plane. Zero and half flux give opposite phases
at zero vorticity [Eq.~\eqref{eq:paired-sectors}]. We match the particle density $n$ numerically.

\textit{From uniform gases to a punctured system.}~
The occupied orbitals give the exact exchange energy
\begin{equation}
 E_x=-\frac12\sum_\sigma\iint
 \frac{|\gamma_\sigma(\mathbf r,\mathbf r')|^2}
 {|\mathbf r-\mathbf r'|}\,d^2r\,d^2r',
 \label{eq:Ex}
\end{equation}
where
$\gamma_\sigma(\mathbf r,\mathbf r')=\sum_{i\in{\rm occ},\sigma}
\varphi_{i\sigma}(\mathbf r)\varphi^*_{i\sigma}(\mathbf r')$.
A gauge transformation changes only the phase of
$\gamma_\sigma$, leaving $E_x$ unchanged.\endgraf
For the two-dimensional uniform gas at zero field, each spin channel
has
$n_\sigma=k_{F\sigma}^2/(4\pi)$ and $\gamma_\sigma(s)=k_{F\sigma}J_1(k_{F\sigma}s)/(2\pi s)$
where $J_1$ is the Bessel function of the first kind of order one.
Direct evaluation of Eq.~\eqref{eq:Ex} gives the exchange energy per unit
area
$e_{x\sigma}^{\rm unif}(n_\sigma)
 =-8/(3\sqrt\pi)n_\sigma^{3/2}$.
Using this result point by point produces the two-dimensional LDA,
$ E_x^{\rm LDA}[n_\uparrow,n_\downarrow]
 =\sum_\sigma\int e_{x\sigma}^{\rm unif}(n_\sigma(\mathbf r))\,d^2r$.

The second reference is the uniform gas in a perpendicular magnetic field.
Uniform occupation of every guiding center makes the physical current vanish
in each spin channel,
$\mathbf j_\sigma=\mathbf j_{p,\sigma}+n_\sigma\mathbf A_{\rm ref}=0$.
This identity is the bridge from the magnetic reference to CDFT: it implies
$\mathbf j_{p,\sigma}/n_\sigma=-\mathbf A_{\rm ref}$ and hence
$\nu_{z,\sigma}=-B_{\rm ref}.$
The exact exchange energy density of the strictly two-dimensional magnetic
gas can then be written~\cite{Miravet2017,Miravet2018}
as $e_{x\sigma}^{\rm mag}(n_\sigma,B_{\rm ref})
 =e_{x\sigma}^{\rm unif}(n_\sigma)\,
 \overline S_1\!\left(f_\sigma\right)$ with Landau-level filling factor
$f_\sigma=2\pi n_\sigma/|B_{\rm ref}|$ \footnote{Here
$\overline S_1(f_\sigma)$ is the dimensionless strict-2D finite-field exchange
factor constructed from the occupied-Landau-level sums of
Ref.~\cite{Miravet2018}; $\overline S_1(f)\to1$ in the zero-field limit.}.
By integrating this exchange energy-density, we obtain  the exchange-only LVA,
$E_x^{\rm LVA}[n_\sigma,\nu_{z,\sigma}]
 =\sum_\sigma\int e_{x\sigma}^{\rm unif}(n_\sigma)
 \overline S_1\!\left(\frac{2\pi n_\sigma}{|\nu_{z,\sigma}|}\right)d^2r.$
Here $B_{\rm ref}=-\nu_{z,\sigma}$ is neither the external magnetic field of
the system under study nor any xc-magnetic field
$B_{{\rm xc},z}$. It is the internal field
that defines the auxiliary uniform reference gas. When the vorticity
vanishes, the LVA reduces to LDA.

We now remove the origin from the plane to obtain the AB electronic domain
$\Omega_{\rm AB}=\mathbb R^2\setminus\{0\}.$
This changes the topology{} without changing the area. A path that
winds around the missing point can no longer be contracted to a point within
the electronic domain. At zero flux the regular AB electron gas solution remains in the trivial sector, $W_\sigma=1$, and recovers the uniform gas solution.

Next, we thread a magnetic flux through the excluded point. The magnetic field vanishes throughout $\Omega_{\rm AB}$.
The vector potential can be removed globally only if the flux is
an integer multiple of the flux quantum. In geometric parlance, the electrons experience a {\em flat connection}:
$\mathbf A=\alpha/r \ \hat{\bm\theta}$ and $\mathbf{B}=0$
where $\alpha=\Phi/\Phi_0$, with
$\Phi_0=h/e$ the single-electron flux quantum when constants are restored and $\hat{\bm\theta}$ is the unit vector pointing in the direction of increasing polar angle.
The (regular) one-particle orbitals are
$\varphi_{km\sigma}=\sqrt{k/(2\pi)}
 J_{|m+\alpha|}(kr)e^{im\theta}$ with energies $\varepsilon_k=k^2/2$.
Every $m\in\mathbb Z$ and $0<k<k_{F\sigma}$ is occupied.

For noninteger $\alpha$, the flux disturbs the density near the puncture, with the disturbance decaying
toward the unchanged bulk density $n_{\infty\sigma}=k_{F\sigma}^2/(4\pi)$ at a large distance $r$ from the hole.
The observable studied here is the defect exchange energy, defined as the exchange excess relative to the zero-flux reference. As in the zero-flux gas, the total exchange
energy is infinite; we subtract the zero-flux contribution at the same
$k_{F\sigma}$ before removing the common spatial cutoffs. This cancels the
shared bulk background and leaves $\Delta E_{x\sigma}^{\rm AB}$, which converges to a finite value and
vanishes at zero flux. Section~S2 of the SM gives the integral and the order of the limits. All energies in Table~\ref{tab:wla} refer to this zero-flux gas.

At generic flux the physical current and vorticity generally do not vanish. The Wilson loop varies with radius. Taking infinity as the reference gives
\begin{equation}
W_\sigma(r)=W_{\sigma,\infty}\exp\!\left[-2\pi i
 \int_{r}^{\infty}r'\nu_{z,\sigma}(r')\,dr'\right],
 \label{eq:Wdecomp}
\end{equation}
where the integration constant $W_{\sigma,\infty}$ is the asymptotic
Wilson loop
\begin{equation}
 W_{\sigma,\infty}= \lim_{r \to +\infty} W_\sigma(r) = e^{-2\pi i\alpha}.
 \label{eq:ab-asymptotic-W}
\end{equation}
Therefore, vorticity determines the radial variation but does not fix
this constant [see also Eq.~\eqref{eq:paired-sectors}]. 

The paired sectors, $2\alpha\in\mathbb Z$, expose most clearly what
vorticity misses. The degenerate channels
$m$ and $-m-2\alpha$ have equal and opposite mechanical angular momenta, so that
$\mathbf j_\sigma= 0$, as in
the magnetized uniform gas and, thus, $\mathbf u_{p,\sigma}=-\mathbf A$ but distinctively
 \begin{align}
  \boldsymbol{\nu}_\sigma=0,~~~ W_\sigma=e^{-2\pi i\alpha}\in\{1,-1\}\;;
 \label{eq:paired-sectors}
 \end{align}
integer flux gives $W_\sigma=1$, the trivial sector. Half-odd-integer flux
gives $W_\sigma=-1$, even though both current and
vorticity vanish. The trivial and half-odd-integer-flux sectors thus have the {\em same} zero
vorticity but {\em different} Wilson loops \footnote{After local removal of $\mathbf A$, orbitals are periodic at integer flux and antiperiodic at half-odd-integer flux.}.

Concerning energies, substitution of the single-particle AB orbitals into Eq.~\eqref{eq:Ex},
with the bulk subtraction defined above, gives the defect excess exchange energy.
The excess is periodic in $\alpha$ with period
one and unchanged by flux reversal. We therefore introduce the reduced sector
coordinate $\beta\in[0,1/2]$ from the asymptotic Wilson loop constructed from
the paramagnetic velocity:
\begin{equation}
 \beta(W_{\sigma,\infty})=\frac{\arccos\left( \operatorname{Re} W_{\sigma,\infty} \right) }{2\pi}.
 \label{eq:ab-beta}
\end{equation}
Here $\operatorname{Re}$ denotes the real part.
Uniform coordinate scaling at fixed Wilson-loop sector gives:
\begin{equation}
 \Delta E_{x\sigma}^{\rm AB}(k_{F\sigma},W_{\sigma,\infty})
 =k_{F\sigma}\mathcal F\!\left[\beta(W_{\sigma,\infty})\right].
 \label{eq:ab-exchange-W}
\end{equation}
The dimensionless curve $\mathcal F$ is obtained from exact exchange;
in particular, $\mathcal F(0)=0$ and $\mathcal F(1/2)=1/16$.
Periodicity and flux-reversal symmetry give a cosine series. Writing
$\cos(2\pi\ell\beta)=\operatorname{Re}(W_{\sigma,\infty}^{\ell})$ and using
$\mathcal F(0)=0$ puts it in the Wilson-loop form
$
 \mathcal F(\beta)=\sum_{\ell=1}^{\infty}c_\ell
 \left[1-\operatorname{Re}(W_{\sigma,\infty}^{\ell})\right]$.
The coefficients are obtained by Fourier projection of the exact AB curve:
$c_1=0.02382070$, $c_2=0.007621473$, with
$\lim_{\ell \to \infty }\ell^2c_\ell=1/\pi^3$. 
To fit this curve, we keep the
first $M$ coefficients and replace those with $\ell>M$ by their asymptotic
values $1/(\pi^3\ell^2)$. The series with these asymptotic coefficients sums
to $\mathcal{F}^{\infty}=\beta(1-\beta)/\pi$. Correcting its first $M$ coefficients therefore gives
\begin{equation}
 \mathcal F_M^{\rm W}(\beta)
 =\mathcal{F}^{\infty}
 +\sum_{\ell=1}^{M}\left(c_\ell-\frac{1}{\pi^3\ell^2}\right)
 \left[1-\operatorname{Re}(W_{\sigma,\infty}^{\ell})\right].
 \label{eq:wilson-reference}
\end{equation}

Replacing $\mathcal F$ by $\mathcal F_M^{\rm W}$ in
Eq.~\eqref{eq:ab-exchange-W} defines the Wilson-loop fit (WLF)
to the AB defect exchange energy:
\begin{equation}
 \Delta E_{x\sigma}^{\mathrm{AB,WLF}(M)}
 =k_{F\sigma}\mathcal F_M^{\rm W}(\beta).
 \label{eq:wla-ab-excess}
\end{equation}
WLF(2) fits the exchange excess directly. For LDA and LVA we subtract
the respective zero-flux energies at the same $k_{F\sigma}$ before removing
the common spatial cutoff.

LDA responds to the flux through the density alone. LVA also responds
to the vorticity, while WLF(2) uses the asymptotic Wilson loop explicitly.
At every generic flux in Table~\ref{tab:wla}, the magnetic-gas correction
increases the absolute error relative to LDA. At half flux the vorticity
vanishes and LVA reduces to LDA.

Even at half flux, the density differs from that of the zero-flux
uniform gas. Thus Table~\ref{tab:wla} alone cannot tell whether the
LDA error arises from treating the density locally, from omitting the
Wilson loop, or from both.\endgraf
\begin{table}[!htbp]
\caption{Flux defect exchange energy (eV) and signed relative errors (\%) in one spin channel at $k_{F\sigma}=1\,a_0^{-1}$, where $a_0$ is the Bohr radius. The Wilson-loop fit WLF(2) uses the first two Fourier coefficients of the exact AB exchange curve and the asymptotic form for all higher harmonics. LDA, LVA, and 2D-BR are evaluated without fitting to this curve. Periodicity and flux-reversal symmetry restrict the independent flux range to $0\leq\alpha\leq1/2$; zero flux is omitted because the defect energy vanishes.}
\label{tab:wla}
\centering
\begin{tabular}{cccccc}
\hline\hline
$\alpha$ & Exact (eV) & LDA & LVA & Wilson-loop fit & 2D-BR\\ \hline
$1/16$ & $0.483$ & $+0.9$ & $+2.3$ & $+0.7$ & $+0.7$\\
$1/8$  & $0.862$ & $+1.8$ & $+5.7$ & $+0.8$ & $+0.8$\\
$1/4$  & $1.367$ & $+3.9$ & $+10.6$ & $+0.2$ & $+1.7$\\
$3/8$  & $1.624$ & $+5.4$ & $+9.8$ & $+0.2$ & $+2.6$\\
$1/2$  & $1.701$ & $+6.0$ & $+6.0$ & $+0.3$ & $+3.0$\\
\hline\hline
\end{tabular}
\end{table}
We therefore use a scalar Kohn--Sham inversion on the same punctured
plane. At zero flux we adjust a radial potential to reproduce the
half-flux particle density numerically. Both states have zero vorticity,
but $W_\sigma=-1$ at half flux and $+1$ at zero flux. At the finite
cutoffs $R=32\,a_0$ and $S=80\,a_0$ of Eq.~(S1),
the Fock exchange difference (half minus zero flux) is $-1.24$~mHa per
spin. On the fitted grid the LDA and LVA differences are each below
$10^{-6}$~mHa in magnitude (SM, Sec.~S3).

\textit{From explicit topology to orbital imprints.}~
Constructing useful approximations directly from Wilson loops or vorticity is difficult.
The Kohn--Sham representation offers another route{} without enlarging the set of basic variables. Exact exchange is evaluated from
occupied orbitals and their occupations [Eq.~\eqref{eq:Ex}], while advanced
correlation expressions may also involve orbital energies and unoccupied
orbitals.

Next, we analyze whether the
additional orbital information available to a meta-generalized-gradient
approximation (MGGA) \cite{TaoPerdew2005,sun2015strongly} can leave a local imprint of the different reference
branches. Thus, we introduce the positive Kohn--Sham kinetic-energy density
$\tau_\sigma=\sum_{i\in{\rm occ},\sigma}
 |\nabla\varphi_{i\sigma}|^2$
following the convention without a factor $1/2$~\cite{Becke02}. Under a local
phase change,
$\tau_\sigma\to\tau_\sigma+
2\mathbf j_{p,\sigma}\!\cdot\!\nabla\chi+
n_\sigma|\nabla\chi|^2$. Neither $\tau_\sigma$ nor
$j_{p,\sigma}^2/n_\sigma$ is separately gauge invariant, but their changes
cancel in the combination $\ttau_\sigma=\tau_\sigma-j_{p,\sigma}^2/n_\sigma$~\cite{Dobson,Becke02,TaoPerdew2005,FurnessEtAl2015}
or, equivalently,
\begin{equation}
 \ttau_\sigma=\tau_{A,\sigma}-\frac{j_\sigma^2}{n_\sigma},
 \label{eq:mechanical}
\end{equation}
where $\tau_{A,\sigma}=\sum_{i\in{\rm occ},\sigma}
|(-i\nabla+\mathbf A)\varphi_{i\sigma}|^2$, without a factor $1/2$, and
$\mathbf j_\sigma=\mathbf j_{p,\sigma}+n_\sigma\mathbf A$.  
Both terms in Eq.~\eqref{eq:mechanical} are gauge invariant and require no curl.

For the zero-field uniform gas,
$\ttau_\sigma^{\rm unif}=2\pi n_\sigma^2.$
For the uniform magnetic gas
\begin{equation}
 \ttau^{\rm unif}_{\sigma,{\rm mag}}
 =2\pi n_\sigma^2
 +\frac{|\nu_{z,\sigma}|^2}{2\pi}p_\sigma(1-p_\sigma),
 \label{eq:ttaumag}
\end{equation}
where $p_\sigma$ is the fractional part of the filling factor
$f_\sigma=2\pi n_\sigma/|\nu_{z,\sigma}|$. Thus, the occupied Landau orbitals
leave in $\ttau_\sigma$ the same filling-dependent structure that underlies
the magnetic-gas state.

On the punctured plane, the orbital content is already explicit before
specializing the flux:
\begin{equation}
\begin{aligned}
 \tau_{A,\sigma}(r;\alpha)
 &=\frac{1}{2\pi}\int_0^{k_{F\sigma}}\!k^3 \sum_{m\in\mathbb Z}\bigg[ J'_{|m+\alpha|}(kr)^2\\[-2pt]
&+\frac{(m+\alpha)^2}{(kr)^2}J_{|m+\alpha|}(kr)^2
 \bigg] dk,
\end{aligned}
\label{eq:tauA-punctured}
\end{equation}
where the prime denotes differentiation with respect to the Bessel
argument.

At generic flux, the physical current
does not vanish, and the MGGA ingredient is obtained directly as
$\ttau_\sigma(r;\alpha)=\tau_{A,\sigma}(r;\alpha)
-j_\sigma(r;\alpha)^2/n_\sigma(r;\alpha)$. Thus, both terms in
Eq.~\eqref{eq:mechanical} contribute, without introducing an additional
circulation variable.

At paired flux, the degenerate channels $m$ and $-m-2\alpha$ carry opposite
physical currents, so that
$\left.\mathbf j_\sigma\right|_{\rm pair}=0$ and $\left.\ttau_\sigma\right|_{\rm pair}
 =\left.\tau_{A,\sigma}\right|_{\rm pair}.$
Current cancellation therefore does not erase the kinetic contributions
of the individual flux-shifted orbitals. Remarkably, in the trivial $W_{\sigma}=1$ sector (i.e. integer flux) $\ttau_\sigma$ recovers the uniform-gas kinetic reference for $r > 0$. In the nontrivial
$W_{\sigma}=-1$ sector
$\mathbf j_\sigma=\nu_{z,\sigma}=0$, and $\ttau_\sigma$
reduces to the explicitly nonuniform expression
given by Eq. \eqref{eq:tauA-punctured} with 
$\alpha$ being a half-odd integer. The MGGA
ingredient does not reconstruct the Wilson loop; yet, it inherits from the
orbitals a local kinetic imprint of the sector.

\textit{Evaluating the MGGA route.}~
The two-dimensional Becke--Roussel (2D-BR) model provides a direct
test~\cite{BR89,Pittalis07}. Its exchange-hole curvature uses
$D_\sigma=\ttau_\sigma-|\nabla n_\sigma|^2/(4n_\sigma)$, placing the implicit
orbital route beside WLF(2) in Table~\ref{tab:wla}. The choice $k_{F\sigma}=1$
sets only the scale. All defect energies obey the same exchange scaling,
so the relative errors apply at every nonzero density in this model.

2D-BR improves on LDA and LVA at every flux
shown in Table~\ref{tab:wla}. Because the density also changes with flux,
this comparison cannot isolate the contribution of $\ttau_\sigma$
to the improvement. The 2D-BR exchange-hole model was developed for a confined two-dimensional
oscillator~\cite{Pittalis07}{} and requires no refitting here.

\textit{Conclusions.}~
We have shown that the density and all Wilson loops of $\jp/n$ determine $\jp$ up
to gauge. The resulting representation of $E_{\rm xc}$ is exact
whether or not the electronic domain has a hole. Direct integration
along a ring avoids taking the curl of $\jp/n$ and sampling a
dilute interior. When confinement excludes the interior, $W$
supplies information that vorticity alone cannot recover. In real rings and nanotubes, where the interior holds a little density, the Wilson loop construction provides an exact topological condition for the xc energy in the limit of perfect confinement.  \endgraf{} To isolate the role of the Wilson loop, we compared two states of the Aharonov--Bohm gas, one at zero flux ($W=+1$) and the other at half flux ($W=-1$). The two states have matched particle densities and zero vorticity, yet Fock exchange is lower
at half flux, a difference that LDA and LVA necessarily miss.
We found that, remarkably, the
gauge-invariant kinetic-energy density available to meta-GGAs retains
an orbital imprint of the Wilson loop $W$ even when the physical current vanishes.

Furthermore, Wilson loops can enter xc approximations explicitly, even in conventional systems where vorticity determines every loop phase.
Two decades ago, the numerical difficulties associated with vorticity led Zhu and Trickey to call for a gauge-invariant alternative. We answered this call by constructing a proof-of-concept expression inspired by the LVA, with Wilson loops in place of vorticity. In Hooke's atom, we thereby achieved self-consistency without evaluating vorticity or imposing a low-density cutoff.\endgraf While offering practical advantages for conventional systems, Wilson loops of the paramagnetic velocity capture the global phase information that vorticity misses in Aharonov--Bohm geometries. This opens the way to a nonempirical
CDFT treatment of real-space topology in quantum materials{} and devices.

\section*{Acknowledgement}
We thank Giovanni Vignale for stimulating discussions and encouragement during the writing of this manuscript. J.K.D. was supported by the Project CH4.0 under the “Ministero dell’Università e della Ricerca” (MUR) program “Dipartimenti di Eccellenza 2023-2027” (CUP: D13C22003520001).

\section*{AI Use Disclosure}
The authors used generative AI tools (OpenAI Codex and Anthropic Claude) to assist with code development, literature searches, the preparation of diagnostic plots, manuscript drafting and revision, and the checking of selected derivations and calculations. The authors reviewed the AI-assisted content and verified the results. They take full responsibility for the content, interpretations, and conclusions of this work.

\end{document}